\documentclass[]{raa}
\usepackage{graphicx,times}
\usepackage{natbib}
\usepackage{amssymb,amsmath}
\bibpunct{(}{)}{;}{a}{}{,}

\usepackage[pagebackref=true]{hyperref}

\begin{document}

\title{Diffused polarized emission from the Milky Way Galaxy at 216~MHz}
\volnopage{ {\bf 20XX} Vol.\ {\bf X} No. {\bf XX}, 000--000}
\setcounter{page}{1}
\author{Xiaohui Sun\inst{1}, Emil Lenc\inst{2}}
\institute{School of Physics and Astronomy, Yunnan University, Kunming, 650091, P. R. China; {\it xhsun@ynu.edu.cn} \\
\and
Australia Telescope National Facility, CSIRO, Space and Astronomy, PO Box 76, Epping, NSW 1710, Australia\\
\vs \no
   {\small Received 20XX Month Day; accepted 20XX Month Day}
}

\abstract{We present images of polarized intensity and rotation measure (RM) at 216~MHz from an all-sky survey conducted with the Murchison Widefield Array (MWA). These images have an angular resolution of $40\arcmin\times38\arcmin$ near declination of $-27\degr$, a typical rms sensitivity of 9~mJy~beam$^{-1}$ for polarization and a median RM uncertainty of 0.2~rad~m$^{-2}$. An approximate 4000 square degree field near the southern Galactic pole reveals polarized structures with angular scales up to $\sim20\degr$ and RM variations versus Galactic latitude. The polarized emission is Faraday-thin. The median RM is $\sim4.8$~rad~m$^{-2}$ for latitudes between $-90\degr$ and $-70\degr$, which likely originates from the local interstellar medium, providing a critical data set to study properties of magnetized medium in the local structures, such as the Local Bubble. 
}

\authorrunning{X. Sun \& E. Lenc} 
\titlerunning{Diffused polarized emission from the Galaxy}
\maketitle

%
\section{Introduction}           
\label{sect:intro}

Galactic diffuse polarized emission at centimetre or longer wavelengths is caused by synchrotron radiation. As it travels through the interstellar medium (ISM), it experiences Faraday rotation. This process embeds crucial information about magnetic fields, relativistic electrons, and thermal electrons, making the emission an excellent tool for probing the Galactic ISM.  

When Faraday rotation occurs, the polarization angle $\chi$ at wavelength $\lambda$ can be written as $\chi(\lambda)=\chi_0+{\rm RM}\lambda^2$, where $\chi_0$ is the intrinsic polarization angle and RM is rotation measure, defined as the integral of the product of electron density and line-of-sight magnetic field from the source to the observer. In the case of complicated emitting structures, such as multiple emitting components or a mixed emitting and rotating medium, it is more accurate to use the Faraday depth $\phi$, which is a position-dependent RM. 

Due to the broadband multi-channel polarimetry enabled nowadays in most of the major radio telescopes, the RM synthesis technique~\citep{Burn+66, Brentjens+05} can be applied to derive the complex Faraday spectrum $F(\phi)\equiv Q(\phi)+iU(\phi)$, the polarized intensity as a function of the Faraday depth, from the observed complex polarized intensity as a function of wavelength $\mathcal{P}(\lambda^2)\equiv Q(\lambda^2)+U(\lambda^2)$, based on that $\mathcal{P}(\lambda^2)$ and $F(\phi)$ are a Fourier transform pair. If $|F(\phi)|$ exhibits a single peak profile, the location and value of the peak correspond to RM and polarized intensity $P$. Due to the limited bandwidth, $\mathcal{P}(\lambda^2)$ can only be sampled at certain wavelengths, resulting in a spread function in the $\phi$ domain, named the RM spread function (RMSF). The full width to half magnitude (FWHM) of the RMSF determines the uncertainty of RM. For an observation with the maximum wavelength $\lambda_{\rm max}$ and the minimum wavelength $\lambda_{\rm min}$, the FWHM of the RMSF is proportional to $1/\Delta\lambda^2$, where $\Delta\lambda^2=\lambda_{\rm max}^2-\lambda_{\rm min}^2$.

A polarization survey of diffuse Galactic emission at low frequencies ($\lesssim300$~MHz) has two advantages. The first is that $\Delta\lambda^2$ is much larger than at GHz frequencies, which means that the RM uncertainty is much lower. The second is that the polarized emission is from a much shorter distance because of depolarization from a larger Faraday rotation, which provides a unique opportunity to study the very local interstellar medium.   

The low-frequency observations of diffuse polarized emission from the Galaxy have largely been driven by the Low-Frequency Array (LOFAR) and the Murchison Widefield Array (MWA) using the RM synthesis technique.

For LOFAR, \citet{Jelic+14} conducted early observations of the 3C~196 field and found coherent large-scale polarized structures. From the LOFAR two-meter sky survey~\citep[LoTSS,][]{Shimwell+17}, images of $P$ and RM for about 10,\,000 deg$^2$ were obtained~\citep{VanEck+19, Erceg+22, Snidaric+23,Erceg+24a, Erceg+24}. The frequency range is 120-168~MHz divided into 480 channels each with a width of 97.6~kHz, which leads to an FWHM of the RMSF of about 1~rad~m$^{-2}$. The angular resolution is about $5\arcmin$. For the polarization features, the RMs fall in the range of $\pm10$~rad~m$^{-2}$ and the brightness temperature is at a level of a few K. The high resolution enables a multi-wavelength comparison, which shows structures aligned with other tracers of the magnetic field, such as {\sc H\,i}, dust, and starlight polarization~\citep[e.g.][]{VanEck+17,Bracco+20}.   

For MWA, \citet{Bernardi+13} conducted early observations covering 2400~deg$^2$ at 189~MHz with a 32-element prototype of MWA, revealing a wealth of diffuse polarized emission with RMs predominately positive and less than 10~rad~m$^{-2}$ and with brightness temperature up to 13~K. From a deep polarization observation of a 625~deg$^2$ area, \citet{Lenc+16} found polarized structures of angular scales $1\degr-8\degr$ with an average brightness temperature of 4~K. The Faraday depths peaks at about 1~rad~m$^{-2}$, and the structures are estimated at a distance of about 50~pc. Instead of using RM synthesis, \citet{Byrne+22} obtained band averaged $Q$ and $U$ images at 182~MHz and found that the emission structures were predominantly unpolarized for most of the sky areas, which could be caused by bandwidth depolarization. They detected strong polarized emission near right ascension of $0^{\rm h}$ and declination of $-27\degr$, implying low RM there. 

In this paper, we reprocessed data from the GaLactic and Extragalactic All-sky MWA survey at the highest frequency band (200-230~MHz)~\citep[GLEAM,][]{Wayth+15} following the same procedure as described by \citet{Lenc+16} to obtain images of $P$ and RM for a large sky area. The paper is organized as follows: data processing is described in Sect.~\ref{sect:data_processing}, results are shown in Sect.~\ref{sect:results}, discussions are provided in Sect.~\ref{sect:discussion}, and conclusions are presented in Sect.~\ref{sect:con}.

\section{Data processing}
\label{sect:data_processing}

The GLEAM survey was observed in 2013-2014 when MWA contained 128 32-dipole tiles distributed in an area with a diameter of approximately 3~km. This array configuration was well-suited for imaging large-scale polarized diffuse emission because it had a much more dense core than is available in other MWA configurations and other arrays, such as LOFAR. The observations were conducted in drift scans of 112~s snapshots along the declination (Dec). Each night, a declination strip was completed for a range of right ascension (RA), covering the frequency range of 72-231~MHz split into 5 bands each with a width of 30.72~MHz. Each band was observed in turn. The sky was divided into 7 declination strips centered at ${\rm Dec}=-72\degr,\,-55\degr,\, -40\degr,\, -27\degr,\, -13\degr,\, +2\degr,\, +19\degr$. Therefore, week-long observation campaigns were organized to cover the entire declination. The details of the observations were presented by \citet{Wayth+15}. 

GLEAM total intensity data for the frequency range of 72-231~MHz were processed by \citet{Hurley-Walker+17} to obtain a catalog of compact sources. GLEAM polarization data for the frequency range of 200-231~MHz covering the strip of ${\rm Dec}=-27\degr$ were processed by \citet{Riseley+18} and for the frequency range of 169-231~MHz covering all declination strips were processed by \citet{Riseley+20} to obtain catalogs of compact polarized sources. 

In this paper, we reprocessed data from the highest frequency band of 200-230~MHz to study diffuse polarized emission. In total, there were 30 nights of observations. The parameters of these observations, including date, RA range, Dec and number of snapshots, are listed in Table~\ref{tab:obs_param}. 

\begin{table}[!htbp]
\bc
\begin{minipage}[]{100mm}
\caption[]{Observation parameters\label{tab:obs_param}}\end{minipage}
\setlength{\tabcolsep}{5pt}
\small
 \begin{tabular}{cccccc}
  \hline\noalign{\smallskip}
Date & RA range     & Dec           & Calibrator & Number of \\
     & (h)          & ($\degr$)     &            & snapshots \\
  \hline\noalign{\smallskip}
  
2013-08-17 & 19.4--3.2 & +19 & 3C~444 & 45\\
2013-08-08 & 19.4--3.4 & +2 & 3C~444 & 46\\
2013-08-22 & 19.9--3.7 & $-$13 & 3C~444 & 45\\
2013-08-10 & 19.4--3.4 & $-$27 & 3C~444 & 46\\
2013-08-25 & 19.4--3.4 & $-$40 & 3C~444 & 46\\
2013-08-09 & 19.4--3.2 & $-$55 & 3C~444 & 45\\
2013-08-18 & 19.4--3.2 & $-$72 & Pic~A & 48\\
2013-11-11 & 0.1--7.8 & +19 & Hyd~A & 44\\
2013-11-07 & 0.1--7.8 & +2 & Hyd~A & 44\\
2013-11-05 & 0.1--7.8 & $-$13 & Hyd~A & 44\\
2013-11-25 & 0.1--7.8 & $-$27 & Hyd~A & 44\\
2013-11-06 & 0.1--7.8 & $-$40 & Hyd~A & 44\\
2013-11-08 & 0.1--7.8 & $-$55 & Hyd~A & 44\\
2013-11-12 & 0.1--7.8 & $-$72 & Hyd~A & 44\\
2014-03-08 & 6.1--15.8 & +19 & Hyd~A & 55\\
2014-03-06 & 6.1--15.8 & +2 & Hyd~A & 55\\
2014-03-04 & 6.1--15.8 & $-$13 & Hyd~A & 55\\
2014-03-03 & 6.1--15.8 & $-$27 & Hyd~A & 55\\
2014-03-16 & 6.6--16.3 & $-$40 & Hyd~A & 55\\
2014-03-17 & 6.6--16.3 & $-$55 & Hyd~A & 55\\
2014-03-09 & 6.1--15.8 & $-$72 & Hyd~A & 55\\
2014-06-15 & 12.3--22.0 & +19 & 3C~444 & 55\\
2014-06-11 & 12.3--21.0 & +2 & 3C~444 & 49\\
2014-06-13 & 12.3--19.3 & $-$13 & Her~A & 40\\
2014-06-09 & 12.3--22.0 & $-$27 & 3C~444 & 55\\
2014-06-10 & 12.3--22.0 & $-$40 & 3C~444 & 53\\
2014-06-12 & 12.3--18.5 & $-$55 & Her~A & 36\\
2014-06-14 & 12.3--22.0 & $-$72 & 3C~444 & 55\\
2014-06-16 & 18.8--22.5 & $-$13 & 3C~444 & 22\\
2014-06-18 & 15.3--21.8 & $-$55 & 3C~444 & 37\\

  \noalign{\smallskip}\hline
\end{tabular}
\ec
\end{table}

Data processing follows the procedure developed by \citet{Lenc+16}, including calibration, imaging, leakage correction, ionosphere correction, all-sky image construction, and RM synthesis. Calibration and imaging were carried out with the Real Time System~\citep[RTS,][]{Mitchell+08,Ord+10}. The central frequency of the band is 216~MHz, and the entire band was split into 24 coarse channels each with a width of 1.28~MHz. When retrieving the raw data, pre-computed radio frequency interference (RFI) flags with AOFLAGGER~\citep{Offringa+12} were also downloaded and incorporated. No further flagging was performed except to remove the tiles or channels with bad calibration solutions. 

All data processing procedures described below were performed at the China Square Kilometre Array (SKA) Regional Centre Prototype at Shanghai Astronomical Observatory, Chinese Academy of Sciences~\citep{An+22}.

\subsection{Calibration}
Each night, several calibration scans were conducted of a bright source within the primary beam. The chosen calibrator used for each observing session is listed in Table~\ref{tab:obs_param}. The flux densities at 216~MHz and spectral index $\alpha$, defined as $S_\nu\propto\nu^\alpha$ with $S_\nu$ being the flux density at frequency $\nu$, are approximately 60~Jy and $-0.88$ for 3C~444, 249~Jy and $-0.83$ for Pic~A, 224~Jy and $-0.90$ for Hyd A, 390~Jy and $-1.07$ for Her~A, all derived from southern sky surveys~\citep{Slee+77, Slee+95} with flux scale tied to \citet{Baars+77}. The absolute flux density error is about 10\%~\citep{Hurley-Walker+17}.

For each night, the bandpass solution and direction independent complex Jones matrix were derived from a calibrator scan for each coarse frequency channel and applied to all snapshots of that night to correct for the instrumental amplitude and phase variations of  $XX$ and $YY$. Note that the $X$-$Y$ phase cannot be constrained, which would require observations of a strong polarized source as the calibrator. However, such calibrators are very rare at low frequencies. The unconstrained $X$-$Y$ phase causes a leakage from $U$ to $V$ of no more than 20-30\%~\citep{Lenc+16}. A correction based on diffuse polarized emission can result in a 5-10\% improvement in $U$~\citep{Lenc+17}. 

\subsection{Imaging}\label{sect:imaging}
\begin{figure}[!htbp]
  \centering
  \includegraphics[width=0.9\textwidth]{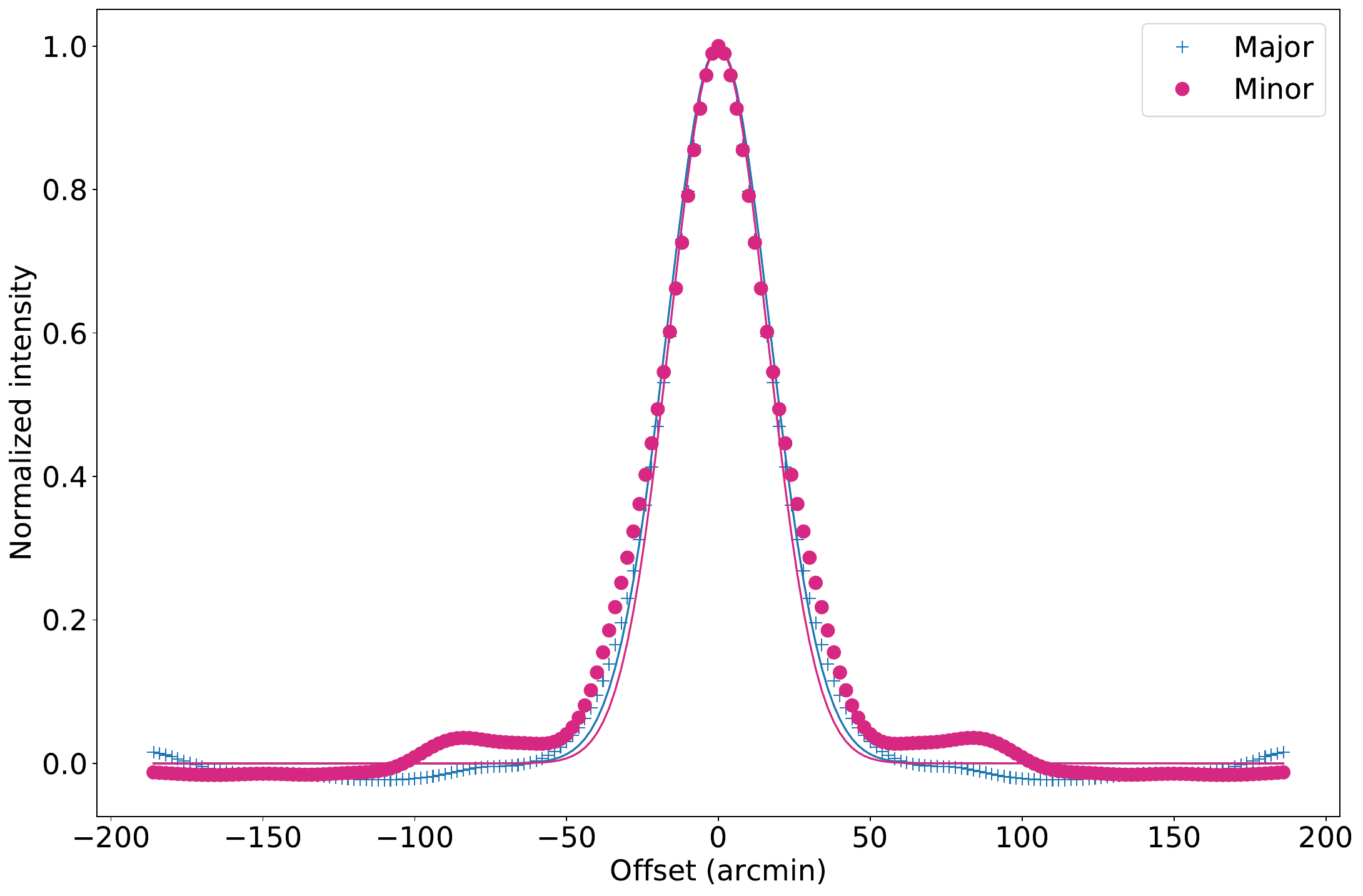}
  \caption{Synthesized beams along major and minor axes at ${\rm Dec}=-27\degr$. The dots indicate the measured values and the lines show Gaussian models of beam widths $40\arcmin$ and $38\arcmin$, respectively.}
  \label{fig:beam}
\end{figure}

We followed \citet{Lenc+16} by tapering $uv$ for baselines larger than $82\lambda$ to only retain large-scale emission. A Briggs weighting~\citep{Briggs+95} with ${\rm robust}=1$ was used, which is very close to the natural weighting. The resulting synthesized beams along the major and minor axes at ${\rm Dec}=-27\degr$ are shown in Fig.~\ref{fig:beam}. Gaussian models with beam widths $40\arcmin$ and $38\arcmin$ are also overlaid. As can be seen, the beam can be well modeled with Gaussian and the levels of sidelobes are very low. We found that sidelobe levels are less than 3\% for a radius up to $10\degr$. Therefore, deconvolution is not necessary and RTS actually does not perform deconvolution. We just used the dirty images from RTS.        

Deconvolution does not greatly affect diffuse polarized structures. As shown by \citet{Lenc+16}, the images from alternative imaging with deconvolution using MIRIAD~\citep{Sault+95} are consistent with the dirty images from RTS for the central area, as MIRIAD does not have the capability of wide-field imaging. The wide-field imaging capability of RTS was verified by comparing dirty images from RTS with those from WSCLEAN~\citep{Offringa+14}.  

The synthesized beam varies with declination. At ${\rm Dec}=-27\degr$ which is close to the zenith, the beam is nearly circular with a beam width along the major axis $\Theta_{\rm maj}\approx40\arcmin$ and a beam width along the minor axis $\Theta_{\rm min}\approx38\arcmin$. Compared with the values at ${\rm Dec}=-27\degr$, $\Theta_{\rm min}$ only varies by less than 2\% throughout the declination; $\Theta_{\rm maj}$ is nearly the same at ${\rm Dec}=-13\degr$ and ${\rm Dec}=-40\degr$, increases by about 7\% at ${\rm Dec}=+2\degr$ and ${\rm Dec}=-55\degr$ and by about 20\% at ${\rm Dec}=+19\degr$ and ${\rm Dec}=-72\degr$. 

We used the RTS to image each individual 112~s snapshot to obtain $I$, $Q$, and $U$ images with field size $25\degr\times25\degr$ at every 1.28-MHz frequency channel. Due to the $uv$ taper, the resolution is nearly the same for all frequency channels. We did not smooth the images at different declinations to a common resolution, which would degrade some of the polarized structures at the declinations close to $-27\degr$. 

Imaging across a 1.28~MHz channel does not cause depolarization. According to \citet{Sokoloff+98}, the depolarization factor due to Faraday rotation within the frequency channel can be written as ${\rm sinc}(2{\rm RM}\lambda_c^2\frac{\Delta\nu}{\nu_c})$, where $\lambda_c$ and $\nu_c$ are the wavelength and frequency at the center of the channel and $\Delta\nu$ is the channel width. For ${\rm |RM|}=10$~rad~m$^{-2}$ which is typically the RM range for diffuse polarized emission at low frequencies, the factor is about 1, meaning that there is no depolarization. 

\subsection{Leakage}
The RTS implemented an analytic primary beam model for a short dipole during calibration to determine the directional instrumental response and during imaging to perform primary beam correction and properly produce $Q$ and $U$. Because $Q=(XX-YY)/2$, errors in the beam models of $XX$ and $YY$ result in leakage in $Q$. The leakage in $U$ is much less since it is from $XY$ and $YX$. However, with the parallactic angle taken into account, some of the leakage in $Q$ also transfers to $U$.

\begin{figure}[!htbp]
  \centering
  \includegraphics[width=0.9\textwidth]{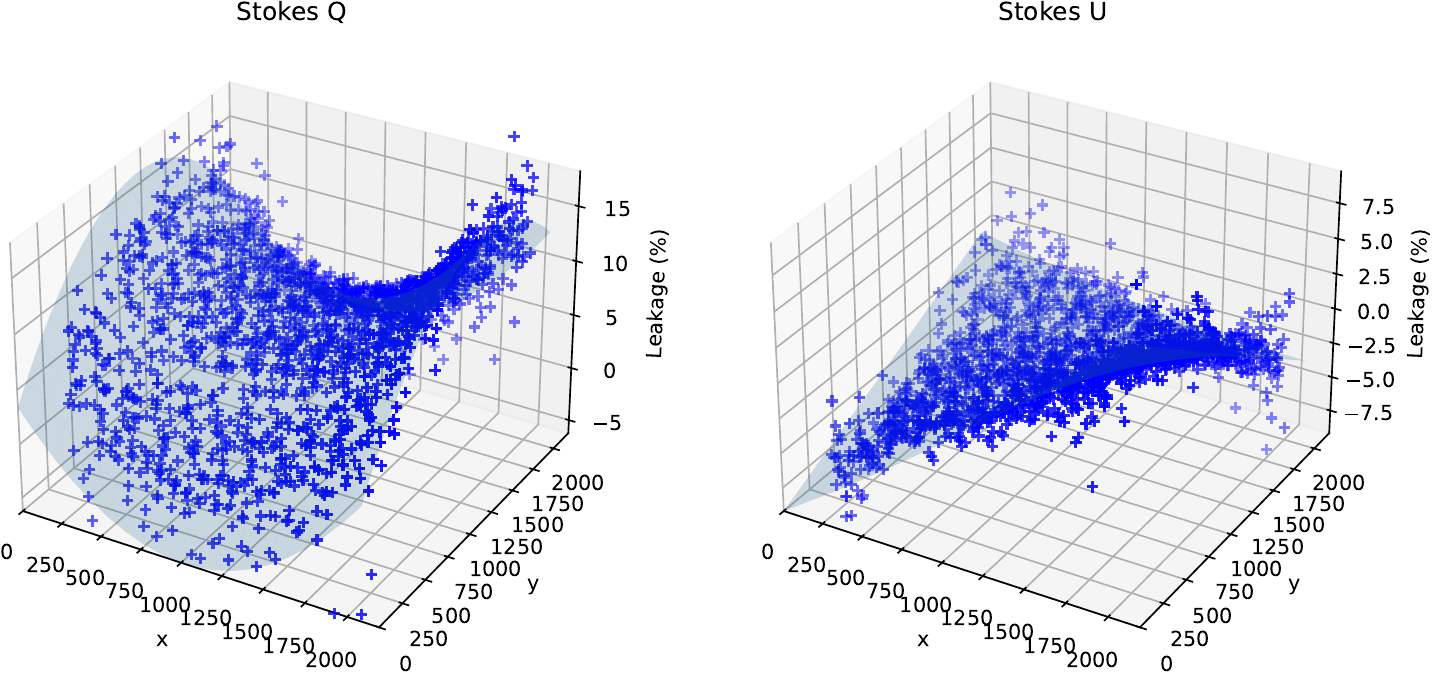}
  \caption{Leakage patterns of $Q$ (left panel) and $U$ (right panel) for ${\rm  Dec}=-27\degr$ observed in August 2013~(Table~\ref{tab:obs_param}). The dots represent values measured from compact sources and the shaded surface is from fitting.}
  \label{fig:leakage}
\end{figure}

We tried to mitigate leakage in $Q$ and $U$ in the image plane, as demonstrated by \citet{Lenc+17}. We imaged each snapshot by removing $uv$ with baselines shorter than $50\lambda$ and using ${\rm robust}=-1$ for the entire band to obtain $I$, $Q$, and $U$ images of compact sources. We assumed that all sources in the field are unpolarized. Therefore, any measurable $Q$ and $U$ from compact sources are predominantly leakage from Stokes I. For each source in the GLEAM catalog~\citep{Hurley-Walker+17}, we derived $(x,\,y,\,Q/I,\,U/I)$ from the images, where $x$ and $y$ are positions relative to the beam center. A bivariate quadratic polynomial was fitted to $(x,\,y,\,Q/I)$ and $(x,\,y,\,U/I)$ for all snapshots of a night to obtain the leakage patterns of $Q$ and $U$. There is approximately 1 polarized source per 79 square degrees~\mbox{\citep{Riseley+18}}, which means that there could be around 8 polarized sources in a $25\degr\times25\degr$ imaging field. The polarized sources occupy a negligible fraction of the total number of sources and do not influence the fitting of the leakage patterns of $Q$ and $U$. In Fig.~\ref{fig:leakage}, an example of leakage patterns for ${\rm Dec}=-27\degr$ is shown, where the median absolute leakages are approximately 7\% for $Q$ and 3\% for $U$.  

The level of leakage is higher toward the edge of the beams and towards declinations further away from ${\rm Dec}=-27\degr$. For ${\rm Dec}=-40\degr,\,-27\degr,\,-13\degr$ with all the RA ranges, the median absolute leakage is approximately 10\% for $Q$ and 4\% for $U$. The leakage in $Q$ is up to $\sim40\%$ for ${\rm Dec}=+2\degr,\,+19\degr$ and the leakage in $U$ is up to $\sim20\%$ for ${\rm Dec}=-72\degr$. 

The leakage patterns of $Q$ and $U$ were multiplied by the $I$ images obtained in Sect.~\ref{sect:imaging}, and then subtracted from the $Q$ and $U$ images of large-scale emission to achieve leakage correction. 

\subsection{Ionospheric correction}
The RM contributed by the ionosphere is at a level of several rad~m$^{-2}$, which causes a large rotation of the polarization angle at 200-230~MHz. Therefore, it is necessary to correct the Faraday rotation caused by ionospheric RM before combining snapshot images of $Q$ and $U$.  

As demonstrated by \citet{Lenc+16}, the ionosphere is quite stable as a function of time and direction over MWA field of view. We used IONFR~\citep{Sotomayor+13} to estimate the ionospheric RM towards the beam center that is fixed during each night of observations. 

\begin{figure}[!htbp]
  \centering
  \includegraphics[width=0.9\textwidth]{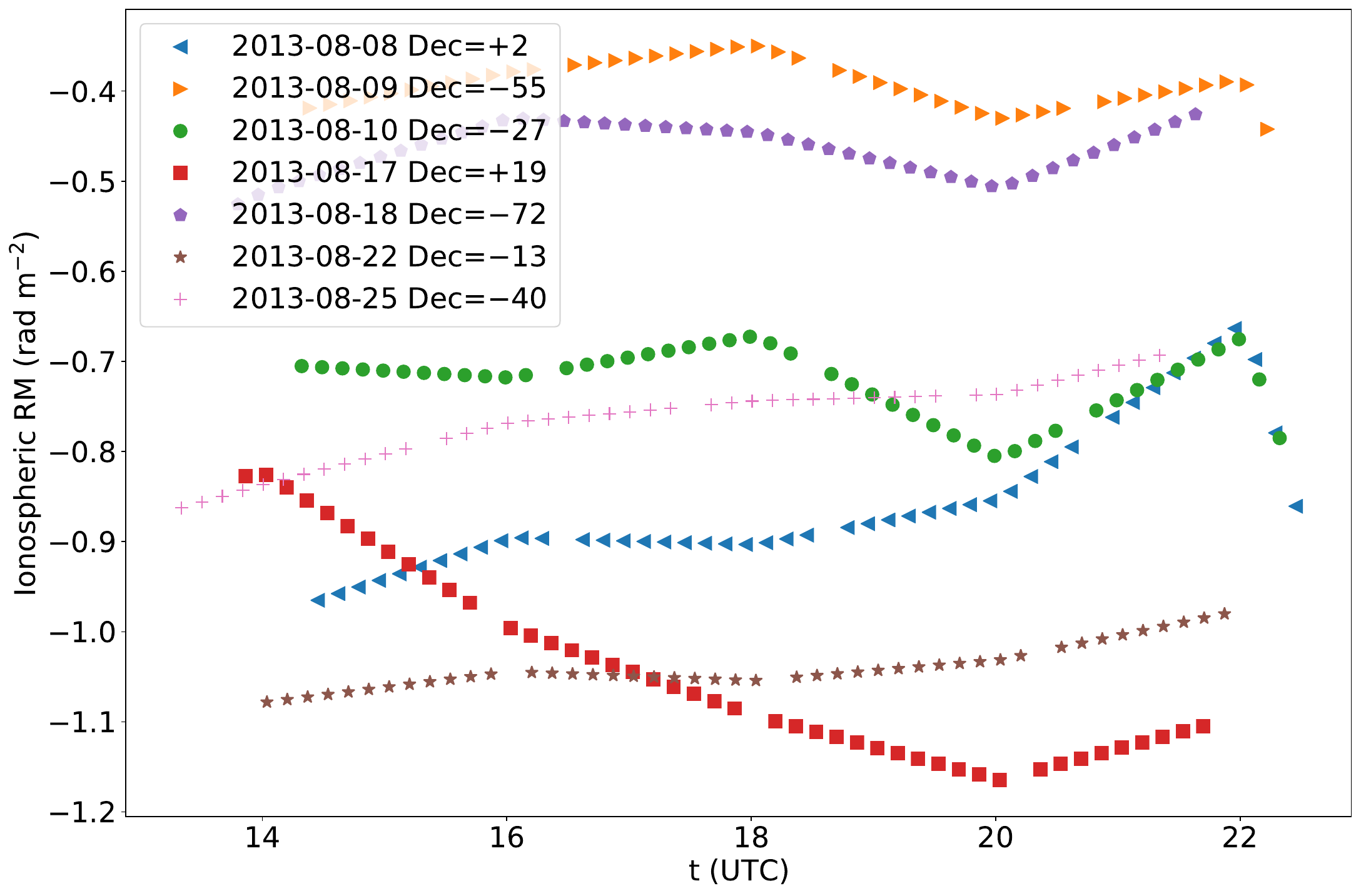}
  \includegraphics[width=0.9\textwidth]{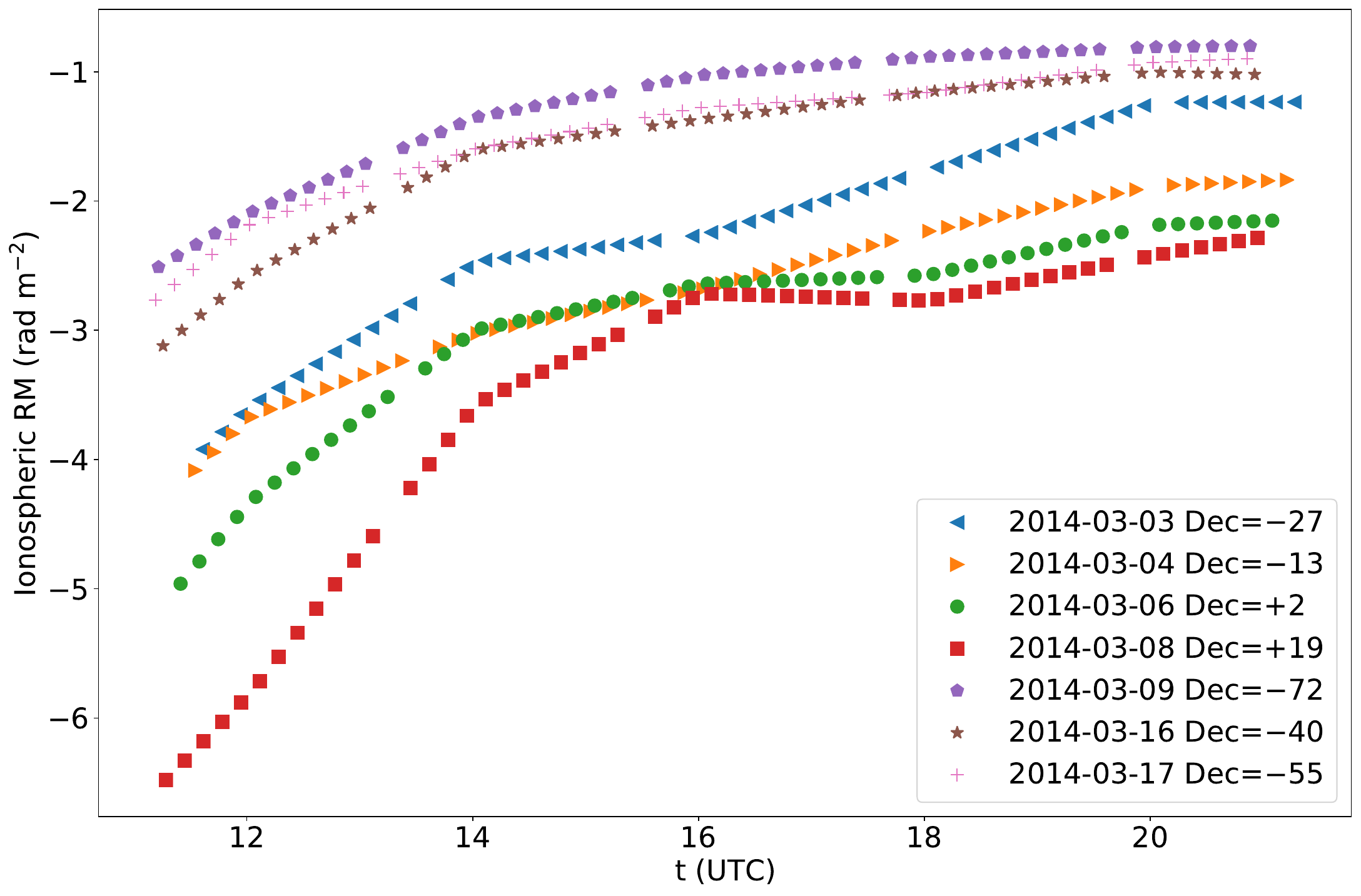}
  \caption{Predicted ionoshperic RM based on IONFR for all declinations observed in August 2013 (upper panel) and in March 2014 (bottom panel).}
  \label{fig:rm_iono}
\end{figure}

The ionospheric RM versus time for each night in August 2013 and in March 2014 is shown in Fig.~\ref{fig:rm_iono}. It can be seen that the ionospheric RM changes smoothly with time for each night, with a maximum variation of $\sim0.4$~rad~m$^{-2}$ in August 2013 and of $\sim4$~rad~m$^{-2}$ in March 2014. The difference in ionospheric RM between two nearby declination strips is smaller than $\sim1$~rad~m$^{-2}$. 

For each leakage-corrected snapshot image of $Q$ and $U$ at each frequency channel, the corrected $Q_c$ and $U_c$ with ionospheric RM were derived as 
\begin{align}
    Q_c = Q \cos(2{\rm RM_{ion}}\lambda^2) + U\sin(2{\rm RM_{ion}}\lambda^2)\\
    U_c = U \cos(2{\rm RM_{ion}}\lambda^2) - Q\sin(2{\rm RM_{ion}}\lambda^2)
\end{align}
where $\rm RM_{ion}$ is the ionospheric RM.

\subsection{All-sky image construction}
After applying leakage and ionospheric RM correction, all of the snapshot images were combined using the SWarp script~\citep{Bertin+02} to form all-sky images of $I$, $Q$, and $U$ at each individual coarse frequency channel. The local root mean squared (rms) $\sigma$ was estimated during the combination and the snapshot images were weighted using $1/\sigma^2$. Then, all-sky frequency cubes of $I$, $Q$, and $U$ were created. 

\subsection{RM synthesis}
The frequency range of 200-230~MHz corresponds to FWHM of 6.5~rad~m$^{-2}$ for the RMSF, and the maximum Faraday depth $\phi$ that can be detected is $\sim167$~rad~m$^{-2}$, with the formulae by \citet[][their Eqs.~(61) and (62)]{Brentjens+05}. 

We applied RM synthesis to the frequency cubes $Q(\nu)$ and $U(\nu)$ to produce dirty Faraday depth cubes $Q(\phi)$ and $U(\phi)$ in the range of $|\phi|\leq100$~rad~m$^{-2}$ with a step of 1~rad~m$^{-2}$. We then ran RM clean~\citep{heald+09} to perform deconvolution in $\phi$ domain to obtain cleaned $\phi$ cubes. We finally searched for peaks in cleaned Faraday spectra $|F(\phi)|=\sqrt{Q(\phi)^2+U(\phi)^2}$ pixel-by-pixel and obtained the peak value and peak location, which corresponds to the polarized intensity $P$ and RM.   

All these steps were conducted with RM-Tools~\citep{vaneck+26}.

\section{Results}
\label{sect:results}
\subsection{All-sky images}

\begin{figure}[!htbp]
  \centering
  \includegraphics[width=0.9\textwidth]{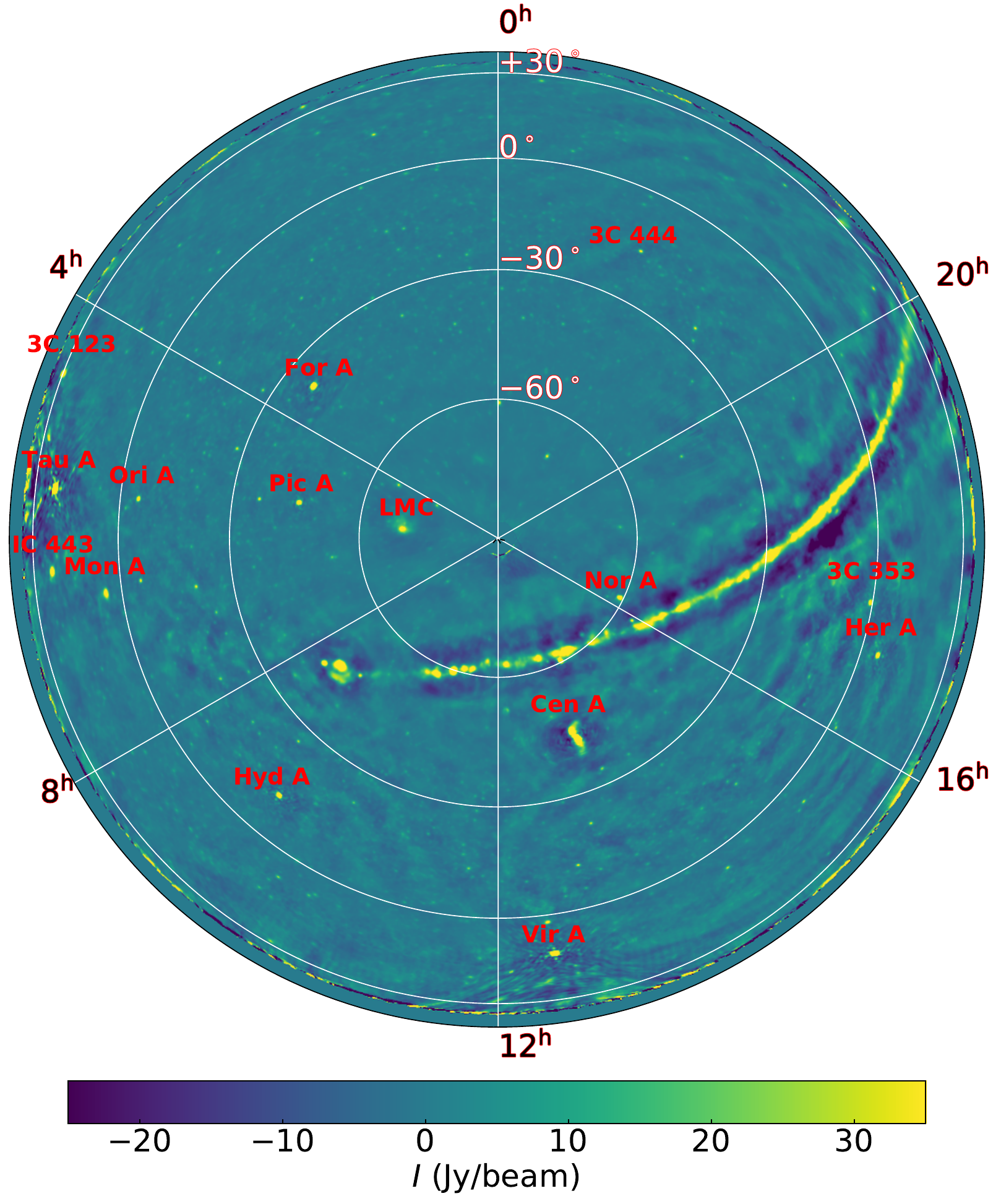}
  \caption{Total intensity image at 216~MHz. Names of prominent sources outside the Galactic plane are marked.}
  \label{fig:allsky_I}
\end{figure}

The $I$ image at 216~MHz derived by averaging all 24 coarse channels is shown in Fig.~\ref{fig:allsky_I}. We measured rms in areas without strong emission along RA of $0^{\rm h}$. The resulting rms is 1.3~Jy~beam$^{-1}$ and varies slightly with declination, which is likely dominated by confusion~\citep{Lenc+16}.

Strong emission can be seen from the Galactic plane, Large Magellanic Cloud (LMC), extragalactic sources such as Cen~A, For A and Vir A, and pulsar wind nebulae such as IC~443 and Tau A (crab nebula). There is negative emission below and above the Galactic plane due to missing short-spacing sampling in $uv$. It might also be partially due to the fact that no deconvolution was performed.  

\begin{figure}[!htbp]
  \centering
  \includegraphics[width=0.9\textwidth]{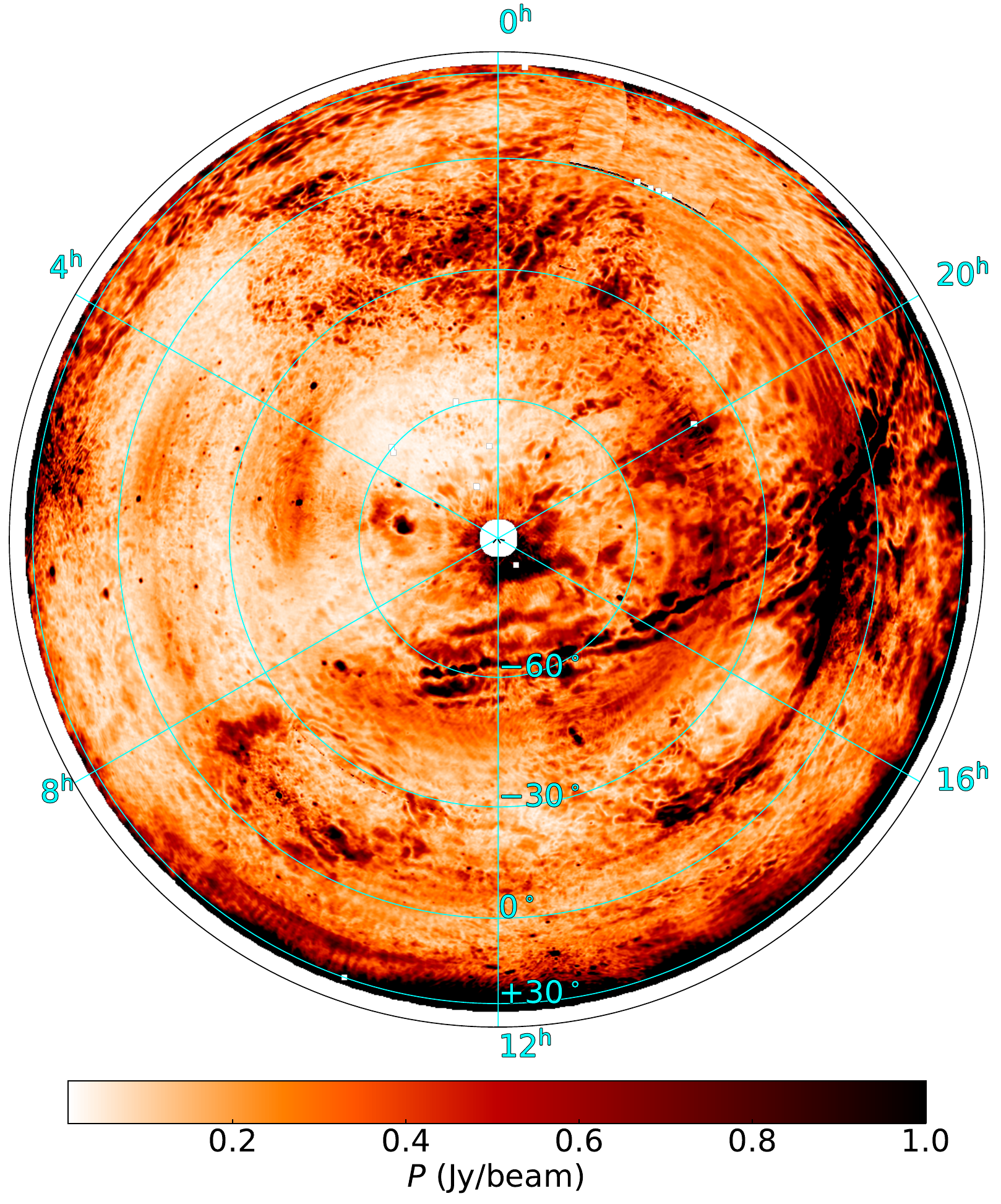}
  \caption{Polarized intensity image at 216~MHz.}
  \label{fig:allsky_P}
\end{figure}

\begin{figure}[!htbp]
  \centering
  \includegraphics[width=0.9\textwidth]{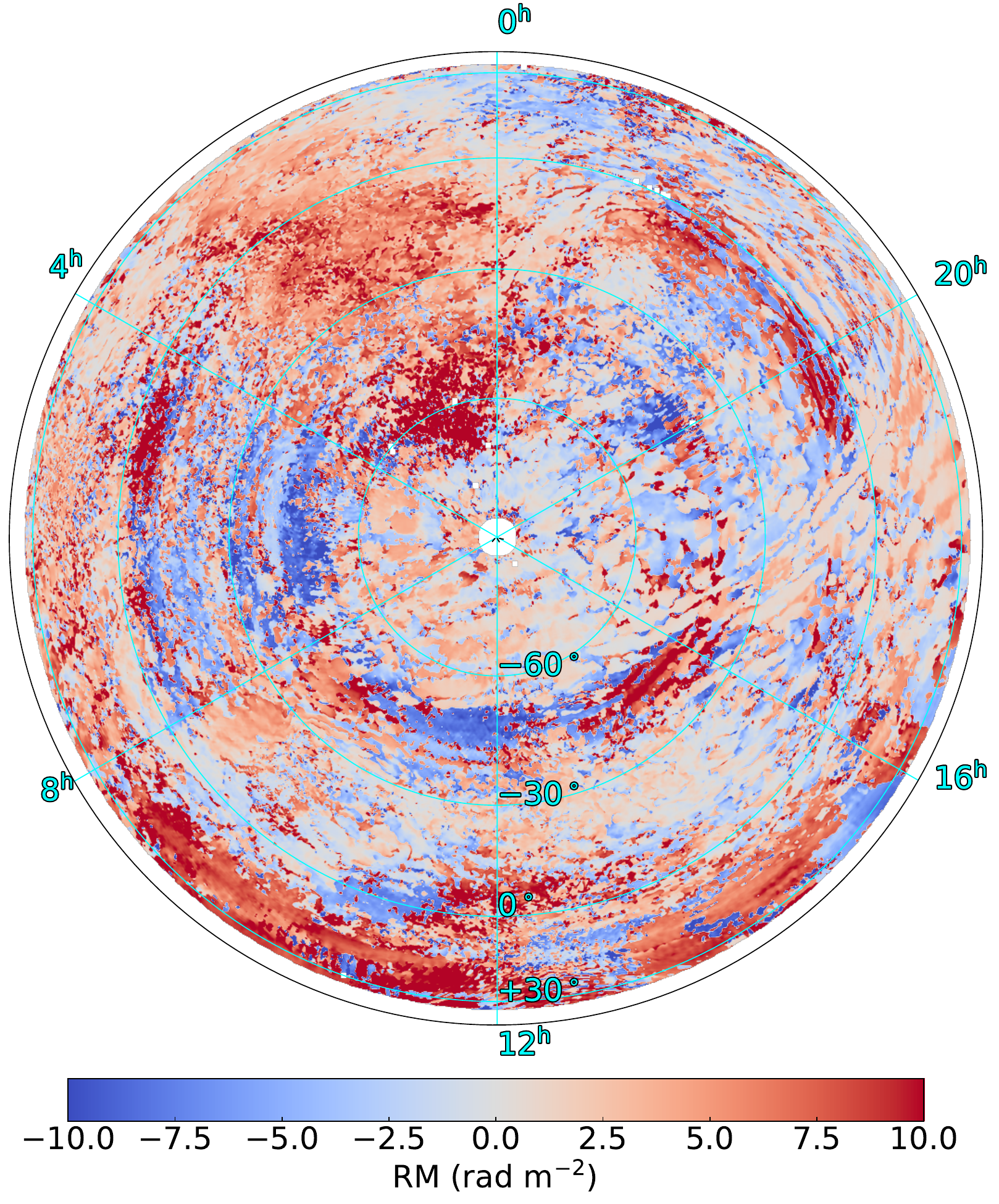}
  \caption{RM image.}
  \label{fig:allsky_RM}
\end{figure}

The $P$ and RM images are shown in Figs.~\ref{fig:allsky_P} and \ref{fig:allsky_RM}, respectively. We measured rms in $P$ from $Q$ and $U$ images at $\phi=-80$~rad~m$^{-2}$ along RA of $2^{\rm h}$, where the emission is dominated by noise. The resulting rms is approximately 9~mJy~beam$^{-1}$ and varies slightly over the declination range between $-70\degr$ and $0\degr$. The rms is about 20~mJy~beam$^{-1}$ outside this declination range. The uncertainty of RM is proportional to the FWHM of the RMSF and $1/({\rm S/N})_P$, where ${\rm (S/N)}_P$ is the signal to noise ratio in $P$~\citep[e.g.][]{vaneck+26}, and thus depends on position. The median RM uncertainty is about 0.2~rad~m$^{-2}$.

\subsection{Areas with spurious polarized structures}
\label{subsect:spurious}

Spurious polarized structures are present in the following areas and should be discarded for scientific analysis. 
\begin{itemize}
    \item Galactic plane area with Galactic longitude $260\degr<l<70\degr$ and Galactic latitude $|b|<10\degr$. The very strong total intensity from the plane and the missing short-spacing information in $uv$ cause the failure of leakage correction.

    \item Areas around $({\rm RA},\,{\rm Dec})=(20^{\rm h}2^{\rm m},\,-42\degr31\arcmin)$ and areas with $15^{\rm h}30^{\rm m}<{\rm RA}<17^{\rm h}50^{\rm m}$ and $-21\degr<{\rm Dec}<+20\degr$. There are spurious structures in $I$, which result in polarized structures after leakage correction.

    \item Strong total intensity sources as shown in Fig.~\ref{fig:allsky_I}. Polarized emission is from residual leakage at a level less than $\sim5\%$.

    \item Areas within $19^{\rm h}<{\rm RA}<22^{\rm h}$ and $-23\degr<{\rm Dec}<+12\degr$, $3^{\rm h}<{\rm RA}<8^{\rm h}$ and $-50\degr<{\rm Dec}<+0\degr$, and $8^{\rm h}30^{\rm m}<{\rm RA}<16^{\rm h}30^{\rm m}$ and $-50\degr<{\rm Dec}<-38\degr$. There are stripes in $P$ and $RM$, which smear out real polarized structures. These stripes move with frequency and are likely caused by stationary RFI picked up by sidelobes of the primary beam.  

    \item Areas within ${\rm Dec}<-72\degr$ and ${\rm Dec}>+19\degr$. These are at the boundary of the declination range. As they have no overlap with neighbouring declinations their sensitivity is poor, resulting in noisy $I$ and $P$ images.  
\end{itemize}

\subsection{Verification}

\begin{figure}[!htbp]
  \centering
  \includegraphics[width=0.9\textwidth]{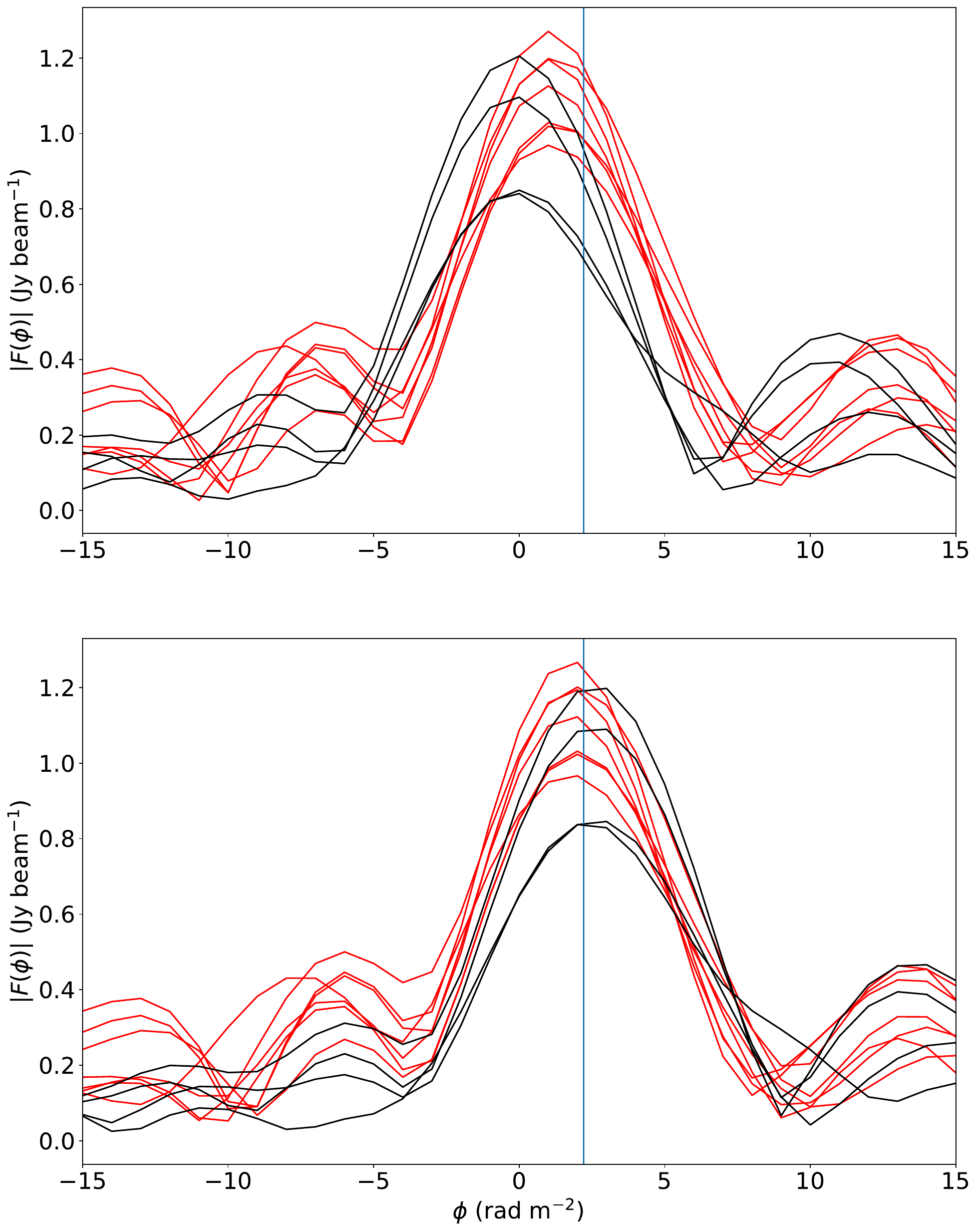}
  \caption{Faraday spectra $|F(\phi)|$ before (top panel) and after (bottom panel) ionospheric RM correction. The red and black lines are from snapshots observed on Aug 10, 2013 and Nov 25, 2013, respectively. The vertical line indicates the final RM from Fig.~\ref{fig:allsky_RM}.}
  \label{fig:fdf}
\end{figure}

The $P$ and RM images after excluding areas with spurious polarized structures are reliable. We select a pixel at $({\rm RA},\,{\rm Dec})=(23^{\rm h}53^{\rm m}33^{\rm s},\,-25\degr31\arcmin12\arcsec)$ and show the Faraday spectra $|F(\phi)|$ in Fig.~\ref{fig:fdf}.

This pixel is very close to the center of the declination strip at ${\rm Dec}=-27\degr$ and covered by snapshots observed on Aug 10, 2013 (red lines in Fig.~\ref{fig:fdf}) and Nov 25, 2013~(black lines in Fig.~\ref{fig:fdf}). Before correction of ionospheric RM (top panel in Fig.~\ref{fig:fdf}), the RMs, namely the peak locations of $|F(\phi)|$, have a scattering of about 0.6~rad~m$^{-2}$; after correction, the RMs converge to the final RM of 2.22~rad~m$^{-2}$ from Fig.~\ref{fig:allsky_RM} with a scattering reduced to about 0.3~rad~m$^{-3}$. Without correcting for ionospheric RM, the large scattering of RM would result in strong depolarization. 

The leakage, if corrected differently by 5-10\%, will mainly influence the polarization in the areas immediately surrounding the strong total intensity sources, such as the Galactic plane and those marked in Fig. 4. These areas, as listed in Sect.~\ref{subsect:spurious}, should be excluded for scientific analysis.

The leakage polarization changes slightly with frequency and has an RM around 0. After ionospheric RM correction, the leakage polarization from weak sources observed at different time will have different RMs and thus may be canceled out after combination. Therefore, the polarized structures in Figs~\ref{fig:allsky_P} and \ref{fig:allsky_RM}, excluding the areas listed in Sect.~\ref{subsect:spurious}, are not influenced by the leakage.

\section{Discussion}
\label{sect:discussion}

\subsection{An approximate 4000 square degree area around the southern Galactic pole}

\begin{figure}[!htbp]
  \centering
  \includegraphics[width=0.9\textwidth]{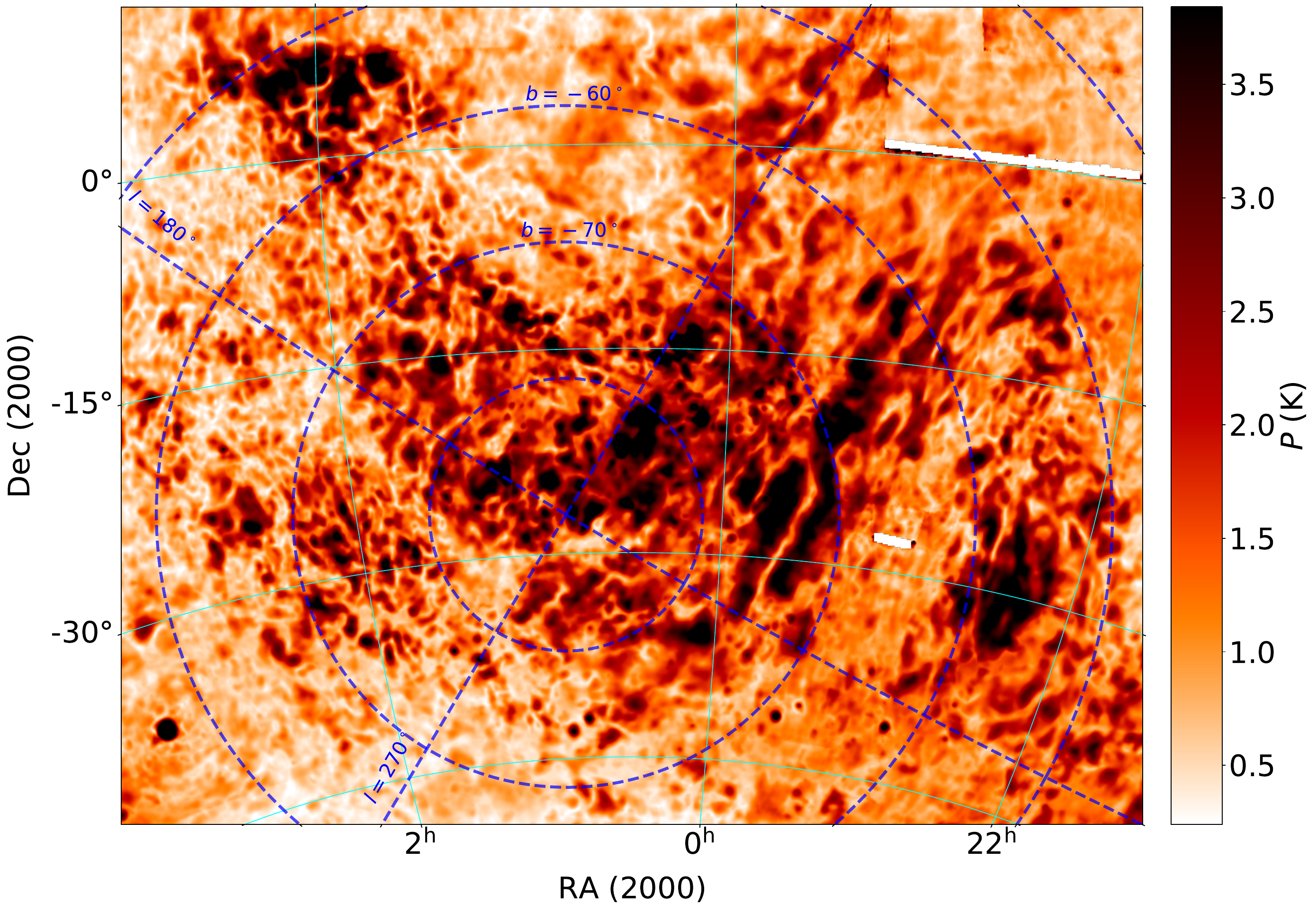}
  \caption{Polarized intensity image at 216~MHz for the area near the south Galactic pole. Grid lines for Galactic coordinates are overlaid.}
  \label{fig:P_1}
\end{figure}

\begin{figure}[!htbp]
  \centering
  \includegraphics[width=0.9\textwidth]{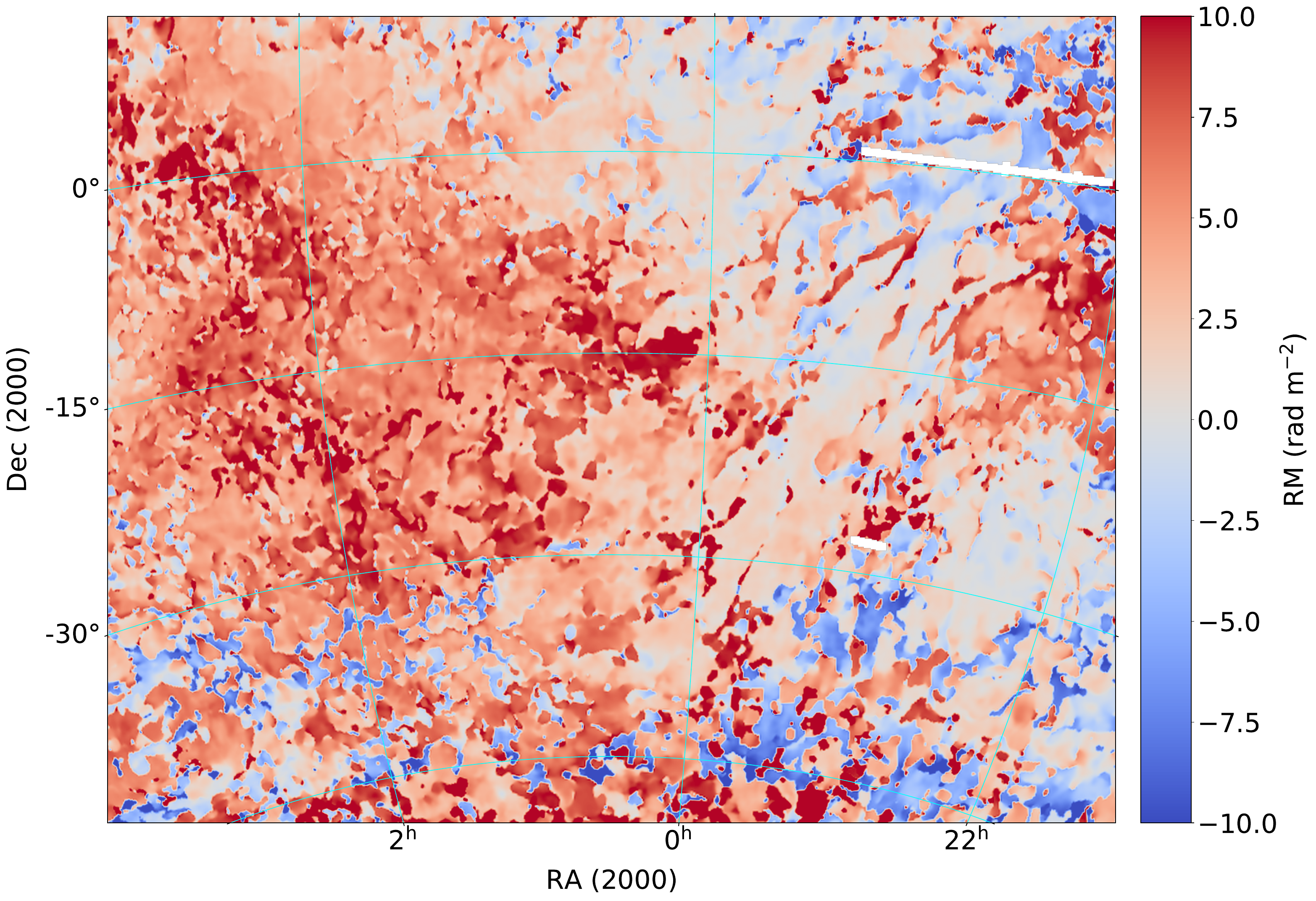}
  \caption{The same as Fig.~\ref{fig:P_1} but for RM image.}
  \label{fig:RM_1}
\end{figure}

The $75\degr\times60\degr$ area centered at $({\rm RA},\,{\rm Dec})=(0^{\rm h}30^{\rm m},\,-20\degr)$ is free of spurious polarized structures, covering from the southern Galactic pole to $b\sim-50\degr$. The images of $P$ and RM are shown in Figs.~\ref{fig:P_1} and \ref{fig:RM_1}, respectively. At the resolution of $40\arcmin\times38\arcmin$ at 216~MHz, 1~Jy~beam$^{-1}$ corresponds to a brightness temperature of $\sim 4.8$~K.

\begin{figure}[!htbp]
  \centering
  \includegraphics[width=0.9\textwidth]{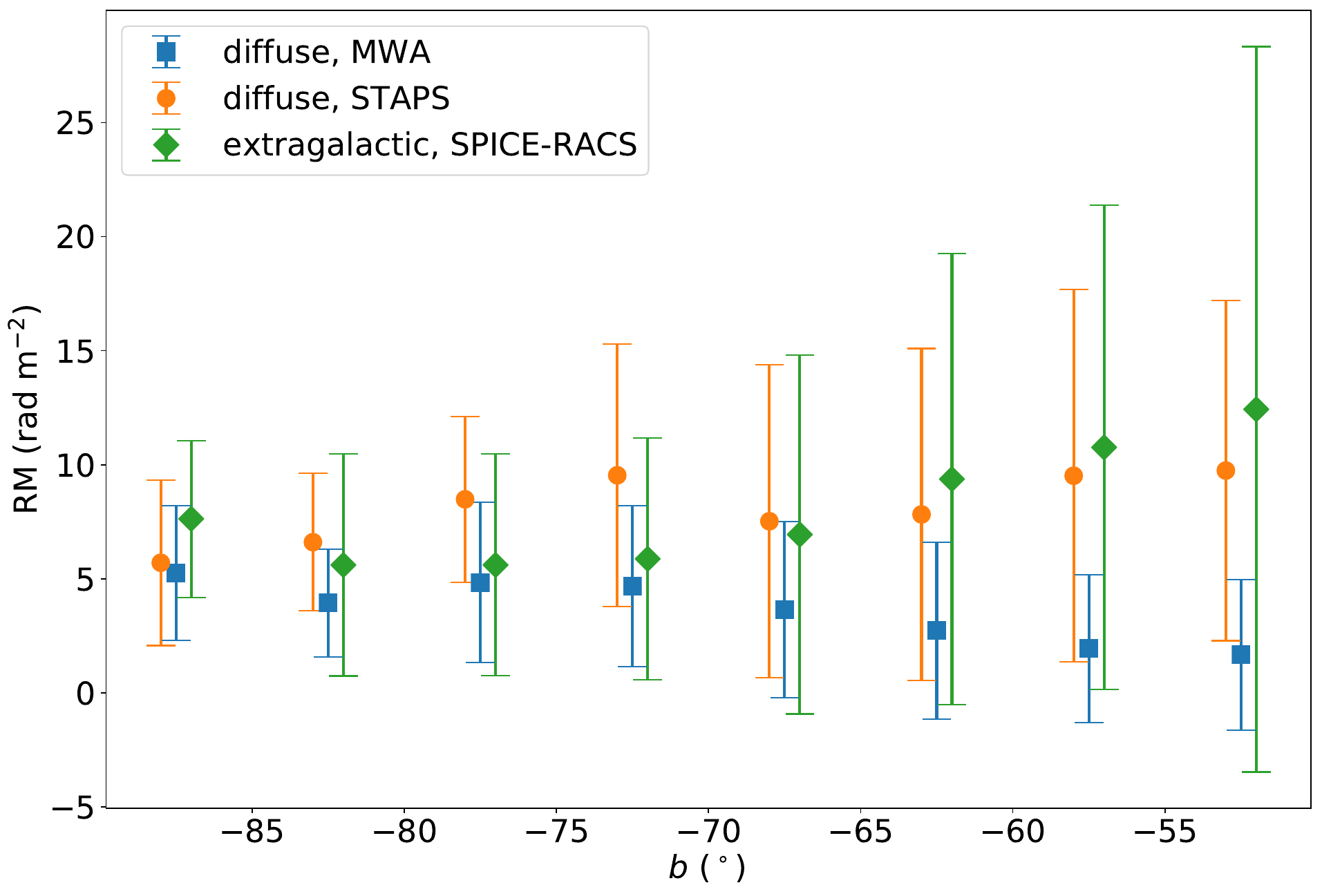}
  \caption{RM versus Galactic latitude. RMs of diffuse polarized emission from STAPS and MWA and RMs of extragalactic sources from SPICE-RACS are all shown. The points indicate the median values and the error bars indicate the standard deviation. Note that the latitudes for STAPS and SPICE-RACS RMs are the same as those of MWA RMs, but were intentionally shifted to clearly show the data points.}
  \label{fig:RM_b}
\end{figure}

The median RMs within the $5\degr$-width annuli centered at $b=-90\degr$ versus the central Galactic latitude of the annuli is shown in Fig.~\ref{fig:RM_b}. It can be seen that RMs are predominantly positive. The RM is $\sim5.3$~rad~m$^{-2}$ towards the pole ($b\lesssim-85\degr$), remains almost constant of $\sim4.8$~rad~m$^{-2}$ from the pole to $b\sim-70\degr$, and gradually decreases to $\sim2$~rad~m$^{-2}$ at $b\sim-50\degr$. Polarized intensity exhibits patchy structures that span a wide range of angular scales. The coherent length is up to about $20\degr$ for the structure centered at $({\rm RA},\,{\rm Dec})=(23^{\rm h}28^{\rm m},\,-22\degr22\arcmin)$, covering the latitude range from $-70\degr$ to $-60\degr$. The polarized intensity is about 5~K for bright emission and is about 1-2~K on average. 

In Fig.~\ref{fig:RM_b}, we also show the latitude profile of RMs of diffuse polarized emission from the Southern Twenty-centimeter All-sky Polarization Survey at 1.3-1.8~GHz~\citep[STAPS,][]{Sun+25} and RMs of extragalactic sources from the Spectra and Polarisation In Cutouts of Extragalactic sources from the Rapid Australian Square Kilometre Array Pathfinder (ASKAP) Continuum Survey~\citep[SPICE-RACS,][]{Thomson+26}.

Near the southern Galactic pole ($b\lesssim-70\degr$), the median RM of extragalactic sources is $\sim5.7$~rad~m$^{-2}$ from SPICE-RACS, consistent with the RM of $\sim6$~rad~m$^{-2}$ derived by \citet{Mao+10} and \citet{Taylor+09}, and slightly higher than that from MWA. Note that the median RMs of diffuse emission from STAPS are higher than those from MWA and from extragalactic sources. For higher Galactic latitudes of $b\gtrsim-70\degr$, the median RMs of diffuse emission from STAPS and of extragalactic sources are very close, both increase with latitudes, and are larger than those from MWA.

\subsection{Properties of the diffuse polarized emission}

Depolarization is very severe at low frequencies as a result of the large Faraday rotation. We define the depolarization factor $f$ as $p_o=fp_i$, where $p_o$ and $p_i$ are observed and intrinsic fractional polarization, respectively. Fractional polarization is the ratio of the polarized intensity to the total intensity. A detailed discussion of the depolarization scenarios was presented by \citet{Sokoloff+98}. For depth depolarization, where thermal and non-thermal gas are mixed, $f\propto{\rm sinc}(2{\rm RM}\lambda^2)$, assuming that the mixture is uniform. For beam depolarization, $f\propto\exp(-2\delta_{\rm RM}^2\lambda^4)$, where $\delta_{\rm RM}$ is the scattering of RM of the turbulent medium in front of the polarized emission, and the fluctuation scale of RM is less than the beam width. If RM in the foreground medium has a large scale gradient instead of a small scale scattering, the polarization angle within the beam gradually changes, causing depolarization with $f\propto\exp(-2\Delta{\rm RM}^2\lambda^4)$~\mbox{\citep[e.g.][]{Schnitzeler+15}}, where $\Delta{\rm RM}$ is the change in RM across the beam. 

For a depolarization factor of $f\gtrsim1/e$ at 216~MHz, $|{\rm RM}|\lesssim0.5$~rad~m$^{-2}$ for depth depolarization, $\delta_{\rm RM}\lesssim0.4$~rad~m$^{-2}$ for beam depolarization or $\Delta{\rm RM}\lesssim0.4$~rad~m$^{-2}$ corresponding to an RM gradient less than 0.6~rad~m$^{-2}$~deg$^{-1}$. The large scale RM measured from MWA varies slowly, as can be seen from Fig.~\ref{fig:RM_b}. This may suggest that the RM gradient does not play a major role in depolarization.

\subsubsection{Near the southern Galactic pole with $b\lesssim-70\degr$} 

At 216~MHz, with an RM of 5~rad~m$^{-2}$ near the southern Galactic pole (Fig.~\ref{fig:RM_b}), $f$ is approximately 0.02 with depth depolarization, which means a nearly complete depolarization. Therefore, the mixture of synchrotron-emitting and Faraday-rotating medium can be ruled out. Namely, the polarized structure is Faraday-thin, and the RM is mainly from the thermal gas in front of the polarized emission.  

Near the southern Galactic pole, the RM after averaging all Galactic longitudes, ${\rm RM}(b)$, depends only on the vertical magnetic field $B_z$ as the contribution from the horizontal magnetic field cancels out~\citep[see e.g.][]{Mao+10}. Assuming that $B_z$ is uniform, ${\rm RM}(b)\approx 0.81 B_z {\rm DM_\perp}(z)$, where ${\rm DM_\perp}(z)$ is the dispersion measure (DM) multiplied by $\sin(|b|)$, namely the integral of the electron density $n_e$ from the Galactic mid-plane to a height $z$ above the plane. Based on the most recent model of the Galactic thermal electron density~\citep{Ocker+26}, the $z$ distribution of $n_e$ can be modeled as a thick disk. 

The RM of extragalactic sources is from the entire thick disk, thus ${\rm RM}(b)$ is proportional to ${\rm DM_\perp}(\infty)$ and should be constant; whereas the RM of diffuse emission from MWA is from part of the disk and is proportional to ${\rm DM_\perp}(z)$. Therefore, the distance to the polarized diffuse emission near the southern Galactic pole observed with MWA would be about 1.3~kpc provided with a scale height of 1.59~kpc for the thick disk~\citep{Ocker+26}. 

Such a large distance of 1.3~kpc is unlikely because the fluctuating foreground RM will cause strong beam depolarization. The scattering of RM can be estimated as $\delta_{\rm RM}\approx 0.81\langle n_e\rangle B_{\rm ran}\sqrt{Ll}/2\sqrt{3}$~\citep[e.g.][]{Gaensler+01}, where $\langle n_e\rangle$ is the average thermal electron density, $B_{\rm ran}$ and $l$ are the strength and fluctuation scale of the random magnetic field, and $L$ is the path length. In the solar neighborhood, the strength of the random field is about 2-4 times that of the regular field~\citep[][]{Haverkorn+15}. For $\langle n_e\rangle\sim0.02$~cm$^{-3}$~\citep{Ocker+26}, $B_{\rm ran}\sim4$~$\mu$G with the regular field of 2~$\mu$G~\citep[e.g.][]{Han+17}, and $l\sim10$~pc~\citep{Haverkorn+08}, $\delta_{\rm RM}$ is estimated to be about 2~rad~m$^{-2}$, resulting in a complete depolarization. Even reducing the distance by a factor 10 to $\sim130$~pc, $\delta_{\rm RM}$ is still about 0.7~rad~m$^{-2}$, still large enough to cause complete depolarization. Therefore, the distance to the polarized emission should be much smaller than 1.3~kpc. 

It is very intriguing to see that the RMs of the diffuse polarized emission from STAPS are larger than those of extragalactic sources (Fig.~\ref{fig:RM_b}), since the former contains the contribution of part of the Galaxy whereas the latter contains the contribution from the entire Galaxy. It could be that there is a field reversal between the polarized emission observed by STAPS and the edge of the Galaxy. A thorough investigation by comparing the polarized intensity is beyond the scope of this paper.  

\subsubsection{Further away from the southern Galactic pole with $b\gtrsim-70\degr$}

Further away from the southern Galactic pole, the median RMs of diffused polarized emission from MWA decrease to $\sim2$~rad~m$^{-2}$ at $b\sim-50\degr$, much less than those from STAPS and extragalactic sources~(Fig.~\ref{fig:RM_b}). Here, ${\rm RM}(b)$ also contains a contribution from the horizontal magnetic field. Assuming a magnetic field of 2~$\mu$G~\citep{Han+17} and an electron density of 0.02~cm$^{-3}$~\citep{Ocker+26}, the distance is about 60~pc, indicating that the polarized emission for the latitudes of $b\lesssim-50\degr$ observed with MWA is from the local interstellar medium.

\subsection{RM from the Local Bubble?}

The primary feature of the local interstellar medium is the local bubble, where the Sun is roughly located at the center. The Local Bubble can be clearly delineated in the dust maps that have been constructed recently~\citep{Edenhofer+24, O'Neill+24}. 

Models and simulations have shown that the Local Bubble can contribute RM. \citet{Korochkin+25} modeled the local bubble as a spherical shell with a thickness of 30~pc that compresses the ambient interstellar medium and thus possesses an enhanced magnetic field of $\sim14$~$\mu$G and an enhanced thermal electron density of $\sim0.04$~cm$^{-3}$. This can produce $|{\rm RM}|$ up to $\sim14$~rad~m$^{-2}$, which can fully account for the RM observed with MWA. \citet{Pelgrims+25} conducted similar modeling but with more realistic derivation of magnetic field in the shell, and presented RM contributed by the Local Bubble towards the Galactic poles. \citet{Maconi+25} produced RM images from an analog of the Local Bubble in their simulations. Note that the analog does not exhibit a strong shell as in the models by \citet{Korochkin+25} and \citet{Pelgrims+25}.

In the models and simulations, RMs of the Local Bubble were compared to those of extragalactic sources. For $b\gtrsim-70\degr$, RMs of extragalactic sources show a trend of increasing, while RMs of diffuse emission from MWA show a trend of decreasing, although the errorbars are quite large~(Fig.~\ref{fig:RM_b}). This means that RMs of extragalactic sources contain an extra contribution from the structures beyond the Local Bubble. If the RMs from MWA represented the contribution from the Local Bubble, they would be better suited to constrain models of the Local Bubble.  

\section{Conclusion}
\label{sect:con}
All-sky images of diffuse polarized emission from the Milky Way Galaxy at low frequency ($\lesssim300$~MHz) probe properties of magnetized local interstellar medium. However, such kinds of images are rare at the moment. 

We reprocessed data from the GLEAM survey covering the frequency range of 200-230~MHz and the sky area of $-90\degr<{\rm Dec}<+30\degr$ to obtain $I$, $Q$, and $U$ images across $24\times1.28$-MHz frequency channels. Instrumental polarization leakage and Faraday rotation caused by the ionosphere were corrected. After applying RM synthesis, we obtained the all-sky polarized intensity image at 216~MHz and the all-sky RM image. These images have an angular resolution of $40\arcmin\times38\arcmin$ near ${\rm Dec}=-27\degr$, a typical rms sensitivity of 9~mJy~beam$^{-1}$ for $P$, and a median RM uncertainty of 0.2~rad~m$^{-2}$. Areas with spurious polarized structures were explicitly listed and should be discarded for scientific analysis.   

We extracted an approximate 4000 square degree field near the southern Galactic pole to show polarized structures with angular scales up to $\sim20\degr$ and RM variation versus $b$. We find that the median RM from MWA is $\sim4.8$~rad~m$^{-2}$ for $-90\degr<b\lesssim-70\degr$, slightly less than the RM of $\sim5.7$~rad~m$^{-2}$ from extragalactic sources. The polarized emission observed with MWA is Faraday-thin, and the RM is from foreground. Due to beam depolarization, the distance from the polarized emission is small, and the RM is likely from the local interstellar medium.

If the RM measured with the MWA observations were contributed to by the Local Bubble, it would help to constrain the geometry, magnetic field, and thermal electron density of the Local Bubble.

\normalem
\begin{acknowledgements}
We thank the reviewer for valuable comments that improved the paper. XS is supported by the National SKA Program of China (Grant No. 2022SKA0120101) and the National Natural Science Foundation of China (No. 12433006). XS would like to thank Prof. Tao An and his group for providing tremendous support on using the computing resources on the China SKA Regional Center Prototype.
\end{acknowledgements}

\bibliographystyle{raa}
\bibliography{bibtex}

\end{document}